\documentclass[aps,prl,preprintnumbers,nofootinbib,amsmath,amssymb,superscriptaddress,10pt,twocolumn]{revtex4-2}

\usepackage{graphicx}          
\usepackage{xcolor}            
\usepackage{bm}                
\usepackage{hyperref}          
\hypersetup{
    colorlinks = true,
    citecolor  = blue!60!black,
    linkcolor  = blue!60!black,
    urlcolor   = blue!60!black,
}
\usepackage{orcidlink}

\newcommand{\zS}{z_S}
\newcommand{\zL}{z_L}
\newcommand{\Mlz}{M_{Lz}}                   
\newcommand{\sigv}{\sigma_v}                
\newcommand{\thetaE}{\theta_E}              
\newcommand{\xiE}{\xi_E}                    

\newcommand{\DL}{D_L}
\newcommand{\DS}{D_S}
\newcommand{\DLS}{D_{LS}}

\newcommand{\wfreq}{w}                      
\newcommand{\Ff}{F(f)}                      
\newcommand{\Sn}{S_n(f)}                    

\newcommand{\Nyr}{\mathcal{N}}              
\newcommand{\Rbbh}{R_\mathrm{BBH}}         
\newcommand{\dNdtdz}{\frac{dN}{dt\,dz}}
\newcommand{\dtaudzdv}{\frac{d\tau}{dz_L\,d\sigv}}
\newcommand{\Pmicro}{P_\mathrm{micro}}

\newcommand{\phisv}{\phi(\sigv)}            
\newcommand{\SigE}{\Sigma_e}               
\newcommand{\Reff}{R_e}                     
\newcommand{\SFRD}{\psi_\mathrm{MD}}       

\newcommand{\Msun}{M_\odot}

\newcommand{\CUHK}{Department of Physics, Chinese University of Hong Kong, Sha Tin, Hong Kong}
\newcommand{\KUL}{Leuven Gravity Institute, KU Leuven, Celestijnenlaan 200D box 2415, 3001 Leuven, Belgium}

\begin{document}

\title{Embedded Microlensing Detection Rates in the Einstein Telescope from Binary Black Hole Mergers}

\author{Kailib~Ryan~Doney\,\orcidlink{0009-0000-8000-6231}}
\affiliation{\CUHK}
\affiliation{\KUL}

\author{Otto~Hannuksela\,\orcidlink{0000-0002-3887-7137}}
\affiliation{\CUHK}

\begin{abstract}
Microlensing effects on gravitational wave signals are expected to occur when a gravitational wave signal is lensed by an object roughly the size of the gravitational wave wavelength. Due to the abundance of stellar fields within galaxies, we expect strongly lensed gravitational wave signals to also carry the effect of microlensing, we refer to this combined case as embedded microlensing. Current detectors have yet to detect a strong lensing event, but the Einstein Telescope, with its order of magnitude higher sensitivity, is expected to be able to. Using a lens-galaxy population empirically calibrated to large galaxy and strong-lensing survey catalogues, together with an assumed stellar initial mass function and a per-event Kirchhoff diffraction calculation of the waveform distortion, quantified by a Bayesian log-Bayes-factor statistic, we can estimate the quantity of signals the Einstein Telescope will detect that show evidence of microlensing distortion on their waveforms. We show that in the Einstein Telescope era detection of embedded microlensing will be possible, with a detectable rate of $0.03$ ($0.97$) single-image (two-image) microlensing events per year assuming a stellar only embedded population, and a rate of $0.13$ ($2.61$) microlensing events per year assuming a stellar population containing remnants; conditioned on an event already being strongly lensed, $6.0\%$ to $16.4\%$ show observable microlensing signatures at this same threshold. Considering the presence of these microlensing effects in strongly lensed candidates; in the era of the Einstein Telescope it will be necessary that we already have infrastructure set up to search for these signals, lest they affect our analysis and cause us to miss out on vital information on the interior structure of macro lenses.
\end{abstract}

\maketitle


\section{Introduction}
\label{sec:intro}

A decade after the first detection of gravitational waves (GWs) from compact binary mergers~\cite{Abbott2016}, the LIGO-Virgo-KAGRA (LVK) network has detected 390 events, per the latest Gravitational Wave Transient Catalog (GWTC-5)~\cite{LIGOScientific:2026wfs}.

These gravitational wave signals can undergo gravitational lensing when passing by a massive object such as a galaxy before reaching the observer, producing multiple time-delayed, differentially magnified images of the same merger~\cite{Oguri2018}. At the frequencies relevant to ground-based detectors, wave-optics effects become significant when the lens mass approaches the GW wavelength scale, and a foreground galaxy's own stellar population can produce a further diffraction pattern effect on the waveform. This effect is known as microlensing~\cite{Nakamura1999,Cheung2021,Mishra2021,Diego2019}, and is referred to as embedded microlensing when taking place within a larger galaxy induced macro lens, the gravitational-wave counterpart of the microlensing of strongly lensed quasars by stars in the lens galaxy~\cite{ChangRefsdal1979,ChangRefsdal1984}. It is a distinct observable from the macro-lensing effect, containing information on the stellar mass function and stellar density of the lens galaxy.

Predictions for the first confident detections in upcoming observing runs and with 3G detectors~\cite{Oguri2018,Wierda2021BeyondThe,Barsode2026LensingNot} have motivated previous searches for lensing signatures in LVK data that has so far returned no confirmed detection~\cite{Hannuksela2019}. Embedded microlensing specifically has been the target of dedicated search statistics~\cite{Seo2022ImprovingDetection,Seo2025ResidualTest}, refined search methodology accounting for point-mass template banks and host-galaxy environments~\cite{Gholap2026TemplateBank,Deka2026ImpactOf}, and detectability forecasts for current and near-future detectors~\cite{Yeung2023DetectabilityOf}. For galaxy-scale lenses at macro-magnifications $|\mu| \lesssim 10$, Meena et al.~(2022)~\cite{Meena:2022unp} found that stellar microlensing rarely produces waveform mismatches above $1\%$ for BBH signals in current ground-based detectors, and so should not affect their detection or parameter estimation. Looking to the third-generation era, Shan et al.~(2025)~\cite{Shan:2023ngi} proposed identifying strongly lensed signals through the interference imprint of microlensing, and forecast that more than $10\%$ of the strongly lensed signals detected by a Cosmic Explorer network could be identified this way. The highest-mass BBH event to date, GW231123, has become a first test case: A model-independent search found no strong evidence for lensing~\cite{Chakraborty2026GW231123}, while analyses with embedded-lens models favour microlensing within a strong-lensing galaxy, with false-alarm probabilities below $1\%$~\cite{Goyal2026AcrossThe} and of $2$--$3\%$~\cite{Shan2025GW231123A}, although waveform systematics limit how firmly the event can be called lensed~\cite{Chakraborty2026GW231123,Shan2025GW231123A}. Despite this, there has not yet been a forecast of the embedded microlensing detection rate for the Einstein Telescope that uses exact per-image diffraction together with an explicit posterior-odds detection criterion.

Detecting this effect demands both a high signal-to-noise (SNR) ratio to
resolve the small waveform distortions, and a frequency band broad enough
to probe the relevant lens masses; these are requirements that current
second-generation GW detectors struggle to meet except for the loudest
events, motivating a move to the third-generation (3G). The Einstein
Telescope (ET) is a planned 3G GW detector that will improve strain
sensitivity by an order of magnitude compared to current GW
detectors~\cite{ETdesign2010,Branchesi2023}, increasing both the
detectable BBH merger rate and the number of strongly lensed events with
sufficient SNR to search for the effects of embedded microlensing.

We address this gap by estimating the detectable rate of embedded microlensing by combining a lens-galaxy population calibrated to the Sloan Digital Sky Survey (SDSS) and Sloan Lens ACS Survey (SLACS) catalogues~\cite{Choi2007,Auger2010} with an assumed stellar mass function, and a per-event Kirchhoff diffraction calculation of the waveform distortion. Detection is determined by a posterior-odds threshold built from a Laplace approximation to the log-Bayes factor.


\section{Theoretical Framework}

\subsection{Wave Optics and the Transfer Function}

The strain of a lensed gravitational wave passing close to a point mass lens is given by $\tilde{h}_\mathrm{lensed}(f) = \Ff\,\tilde{h}(f)$, where $\Ff$ is the complex, frequency-dependent amplification factor, described by the dimensionless frequency $\wfreq$~\cite{Nakamura1999}, $4\pi$ times the ratio of the lens's Schwarzschild radius to the GW wavelength:
\begin{equation}
  \wfreq = \frac{8\pi G \Mlz f}{c^3}
  \approx 0.37\left(\frac{\Mlz}{30\,\Msun}\right)\!\left(\frac{f}{100\,\text{Hz}}\right),
  \label{eq:w}
\end{equation}
where $M_L$ is the lens mass and $\Mlz = M_L(1 + \zL)$ its redshifted value. For an isolated point-mass lens, three regimes can be distinguished:
\begin{itemize}
  \item $\wfreq \ll 1$: The GW wavelength greatly exceeds the Schwarzschild radius. The
    wave diffracts around the lens and $|\Ff|^2 \approx 1$, thus there is no detectable lensing imprint.
  \item $\wfreq \gg 1$: The GW wavelength is much smaller than the Schwarzschild radius; geometric optics applies. Two images form with frequency-independent magnifications $\mu_+$ and $\mu_-$ (the magnifications of the two geometric-optics images, of opposite sign); averaged over the rapid interference fringes, $|\Ff|^2 \approx |\mu_+| + |\mu_-|$.
  \item $\wfreq \sim 1$--$100$: This is the wave-optics transition regime, where $|\Ff|^2$ oscillates with frequency; encoding information on the lens mass and geometry.
\end{itemize}
Within the ET band ($5$--$1024\,\text{Hz}$), isolated sub-solar lenses have $\wfreq \ll 1$ throughout, making them invisible to ET; stellar-mass black holes (${\sim}1.5$--$100\,\Msun$) sit at $\wfreq \sim 0.1$--$1$, producing weak but detectable signals; and intermediate-mass black holes (IMBHs, ${\sim}100$--$10^6\,\Msun$) sit at $\wfreq \gtrsim 1$, producing strong signals.

\subsection{Kirchhoff Diffraction Integral}\label{sec:kirchhoff}

The microlensing transfer function $F_\mathrm{total}(f) \equiv F_\mathrm{micro}(f)$ is computed via the Kirchhoff diffraction integral~\cite{Shan:2022xfx,Shan2025WaveEffect}, which captures the full joint Fermat potential of the macro-lens and embedded microlenses simultaneously, including lens-lens cross-terms. We take it as:
\begin{equation}
  F(f) = \frac{w}{2\pi i}
         \int d^2\boldsymbol{x}\;
         \exp\!\left[i w\,\Phi(\boldsymbol{x})\right],
  \label{eq:kirchhoff}
\end{equation}
where, following Shan et al.~\cite{Shan:2022xfx}, the Fermat potential is written in a frame centred on the unperturbed macro-image, with axes along the principal axes of the local macro-lens shear and lengths in units of the Einstein radius of a microlens of mean mass $\langle m\rangle$:
\begin{multline}
  \Phi(\boldsymbol{x}) = \tfrac{1}{2}(1-\kappa+\gamma)\,x_1^2
                       + \tfrac{1}{2}(1-\kappa-\gamma)\,x_2^2 \\
                       - \sum_{j=1}^{N_\star}\frac{m_j}{\langle m\rangle}\ln|\boldsymbol{x}-\boldsymbol{x}_j| \\
                       + \frac{\kappa_\star}{2\pi}\int_{A}\ln|\boldsymbol{x}-\boldsymbol{x}'|^2\,d^2\boldsymbol{x}'.
  \label{eq:fermat}
\end{multline}
Here $\kappa$ and $\gamma$ are the macro-lens convergence and shear magnitude at the image, $\kappa_\star$ is the stellar convergence, and $\boldsymbol{x}_j$ and $m_j$ are the positions and masses of the $N_\star = \kappa_\star A/\pi$ microlenses, placed uniformly at random over a square field of area $A$ centred on the image, with masses drawn from the microlens mass function (\hyperref[sec:appendix_stellar]{Appendix D}). Eq.~\eqref{eq:fermat} follows from expanding the macro-lens Fermat potential to second order about the macro-image: Since the image is a stationary point of that potential, the linear term vanishes and the source position drops out. The stellar part of the convergence is then represented by the point masses, and the last term, the contribution of a uniform sheet of convergence $-\kappa_\star$ covering $A$, removes their mean convergence so that the total remains $\kappa$. For equal microlens masses, Eq.~\eqref{eq:fermat} reduces to Eq.~(8) of Shan et al.~\cite{Shan:2022xfx}. In Eqs.~\eqref{eq:kirchhoff} and~\eqref{eq:fermat}, $\wfreq$ is evaluated with $\Mlz = \langle m\rangle(1+\zL)$, where $\langle m\rangle$ is the mean mass of the sampled microlenses ($\approx 0.33\,\Msun$ for the stars-only population of surviving main-sequence stars and $\approx 0.41\,\Msun$ for the stars+remnants population, which also includes white dwarfs, neutron stars and stellar black holes); this choice only sets the units, since each microlens enters with its own weight $m_j/\langle m\rangle$. Eq.~\eqref{eq:kirchhoff} is evaluated numerically using the \texttt{WaveDiffraction} C++ code package~\cite{Shan:2022xfx,Shan2025WaveEffect}, which evaluates the integral directly for every sampled macro-image at its own $(\kappa, \gamma, \kappa_\star, \zL)$ rather than interpolating a precomputed grid, giving an exact per-realisation result with no interpolation error. Each call draws an independent stellar field from the microlens mass function and returns $|F_\mathrm{micro}(f)|^2$ on the same frequency grid.

\subsection{Waveform Mismatch Statistics}\label{sec:mismatch}

The mismatch statistic captures the \emph{morphology} of the lensing imprint on the
waveform, independently of any change in overall amplitude, motivating its use to
identify wave-optics distortions that a matched-filter search using unlensed
templates would miss even at high SNR.

Defining the noise-weighted inner product $\langle a|b\rangle = 4\,\mathrm{Re}\int a^*(f)\,b(f)/\Sn\,df$, with $\Sn$ the ET noise power spectral density (Supplemental Material~\cite{SupplementalMaterial}), and writing $z(f) = F_\mathrm{total}(f)\,h(f)$ for the lensed waveform, the mismatch statistic is
\begin{equation}
  \mathcal{M}_\mathrm{mismatch}
    = 1 - \max_{t_0,\varphi_0} \frac{|\langle z | h \rangle|}
           {\sqrt{\langle z|z\rangle\,\langle h|h\rangle}},
  \label{eq:mismatch_match}
\end{equation}
where $t_0$ is a time shift and $\varphi_0$ a constant phase rotation applied to the template $h(f)$, both maximised over (equivalent to \texttt{pycbc.filter.match}). For a single macro-image that is well separated in time from the others, as galaxy-scale time delays (hours to months) are much longer than the signal, geometric optics gives a magnified, time-shifted copy of the signal with a constant Morse phase, which the normalisation in Eq.~\eqref{eq:mismatch_match} and the maximisation over $t_0$ and $\varphi_0$ absorb, so $\mathcal{M}_\mathrm{mismatch} \approx 0$ (for the dominant quadrupole mode; with higher modes, a Type~II image can retain a residual signature~\cite{Wang2021}). The micro-images produced by the stellar field are different: Their relative delays are milliseconds or less, so they overlap in time and interfere, imprinting a frequency-dependent modulation that no single time and phase shift can remove. Diffraction suppresses this modulation when $w \ll 1$, as for individual sub-solar stars, but in a dense stellar field it is not removed entirely, and the residual $\mathcal{M}_\mathrm{mismatch} > 0$ is a distortion that a matched-filter search using unlensed templates would miss. We compute $\mathcal{M}_\mathrm{mismatch}$ from the modulus $|F_\mathrm{micro}(f)|$ alone, setting its phase to zero; this captures the frequency-dependent amplitude modulation and gives a lower bound on the mismatch obtained with the phase included.

Using the Laplace approximation to the log-Bayes factor for the lensed vs.\ unlensed hypothesis (\hyperref[sec:appendix_lnb]{Appendix A}), the detection significance per event is
\begin{equation}
  \ln\mathcal{B} \approx \mathcal{M}_\mathrm{mismatch}\,\rho_i^2,
  \label{eq:lnB}
\end{equation}
where $\rho_i^2 = \mu_i\,\rho_\mathrm{unl}^2(\zS)$ is the squared matched-filter SNR of the macro-lensed image $i$, with $\mu_i$ its macro-magnification and $\rho_\mathrm{unl}(\zS)$ the SNR the same merger would have without lensing (\emph{Macro-lens geometry}, below), evaluated for each event rather than fixed to a reference value. $\ln\mathcal{B}$ is sensitive only to events with \emph{waveform distortion} ($\mathcal{M}_\mathrm{mismatch} \gtrsim \rho^{-2}$), not pure-magnification events. An image is counted as showing microlensing when $\ln\mathcal{B}$ exceeds a detection threshold $\Lambda$; since the choice of threshold is a convention, we quote headline rates in terms of the posterior odds below and show how the rate depends on $\Lambda$ in the Supplemental Material~\cite{SupplementalMaterial}.

\subsection{Origin of the Detection Statistics}
\label{sec:stats_origin}

Eq.~\eqref{eq:lnB} is the likelihood-ratio term of a standard Laplace expansion of the evidence integral~\cite{Cornish2007,Vallisneri2012}, evaluated for a lensed signal against its best-fit unlensed template; this treatment has been validated against exact numerical evidence calculations~\cite{DelPozzo2014} and applied to lensed gravitational waves~\cite{Wang2021}. The expansion also contains an Occam term, the logarithm of the ratio of posterior to prior parameter volume, which penalises the lensed hypothesis for its three extra parameters, the macro-lens convergence $\kappa$, shear $\gamma$ and stellar convergence $\kappa_\star$ at the image. Because this forecast takes these parameters from the simulated population rather than fitting them to data, we drop the Occam term; \hyperref[sec:appendix_lnb]{Appendix A} derives Eq.~\eqref{eq:lnB} and estimates the effect of keeping it.

\paragraph{Posterior odds.} Converting $\ln\mathcal{B}$ into posterior odds requires prior odds $p_\mathrm{prior} = W_\mathrm{raw}/\mathcal{N}_\mathrm{tot}$ of a BBH merger being strongly lensed, where $W_\mathrm{raw}$ and $\mathcal{N}_\mathrm{tot}$ are the rates of strongly lensed BBH mergers and of all BBH mergers, respectively, out to $\zS = 3.5$ (this pipeline's upper redshift bound). Both are intrinsic rates, counting every merger with no detection requirement. $p_\mathrm{prior} \approx 2.7\times10^{-4}$ (roughly 1 in 3700, computed from this pipeline's own $W_\mathrm{raw}$, defined in the rate-calculation pipeline below, and $\mathcal{N}_\mathrm{tot}$, the integral of Eq.~\eqref{eq:dNdz}) is therefore the intrinsic strong-lensing fraction; it neglects magnification bias, which would raise the lensed fraction among detected events. Other literature also puts the strong-lensing fraction higher than the value we adopt here: Barsode et al.~(2026)~\cite{Barsode2026LensingNot} report a broader literature estimate of $\sim0.1\%$, and themselves predict $0.53\%$ for a combined third-generation multi-detector network (ET, Cosmic Explorer, and upgraded second-generation detectors). We therefore take our own, ET-only estimate to be a conservative one. Thus,
\begin{equation}
  p_\mathrm{posterior} = p_\mathrm{prior}\,\mathcal{B},
  \qquad \mathcal{B} = e^{\ln\mathcal{B}},
  \label{eq:posterior_odds}
\end{equation}
and we use $p_\mathrm{posterior}$ alongside $\ln\mathcal{B}$.

\paragraph{Sibling-image confirmation.} Eq.~\eqref{eq:posterior_odds} uses
only the most-magnified image $d_1$ of each event. When a second
macro-image $d_2$ of the same strongly-lensed system is \emph{also}
independently detectable (SNR$\geq$8), it carries its own independent
microlensing evidence: $d_2$ samples a different sightline through the
lens galaxy's stellar field than $d_1$, so it has its own mismatch
statistic and SNR, and therefore its own log-Bayes factor $\ln\mathcal{B}_2
\approx \mathcal{M}_{\mathrm{mismatch},2}\,\rho_2^2$ (Eq.~\eqref{eq:lnB}).
We can write the odds of a signal being both strongly lensed and
microlensed as,
\begin{align}
  \ln O_U^{SL+ML} &= \ln\!\left(\frac{O_U^{SL+ML}}{O_U^{SL}}\right) + \ln O_U^{SL} \nonumber\\
    &= \sum_{i=1}^{2}\mathcal{M}_{\mathrm{mismatch},i}\,\rho_i^2 + \ln O_U^{SL},
\end{align}
so that, since $O_U^{SL+ML}/O_U^{SL}$ is by definition the odds of
strongly lensed plus microlensed against strongly lensed alone,
\begin{equation}
  \ln O_{SL}^{SL+ML} = \sum_{i=1}^{2}\mathcal{M}_{\mathrm{mismatch},i}\,\rho_i^2
    = \ln\mathcal{B}_1 + \ln\mathcal{B}_2.
  \label{eq:two_image_lnB}
\end{equation}
Both images' mismatch-based Bayes factors therefore combine
multiplicatively into a single two-image Bayes factor
$\mathcal{B}^{(2)} = \mathcal{B}_1\mathcal{B}_2 = O_{SL}^{SL+ML}$, which
replaces $\mathcal{B}$ in Eq.~\eqref{eq:posterior_odds} for these events,
\begin{equation}
  p_\mathrm{posterior}^{(2)} = p_\mathrm{prior}\,\mathcal{B}_1\,\mathcal{B}_2.
  \label{eq:posterior_odds_two_image}
\end{equation}


\section{Rate Calculation Pipeline}
\label{sec:pipeline}

We evaluate $\Nyr$, the expected number of detectable embedded microlensing events per year, by Monte Carlo importance sampling; a catalogue of $n_\mathrm{events}$ lensed BBH events is drawn from the joint $(z_S, z_L, \sigv)$ distribution weighted by the BBH merger rate and strong-lensing cross-section (\hyperref[sec:appendix_bbh]{Appendices B} and~\hyperref[sec:appendix_galpop]{C}), and for each event the macro-lens and stellar-field steps give $(\kappa, \gamma, \kappa_\star)$, from which the exact Kirchhoff evaluation yields $\ln\mathcal{B}$ (Eq.~\eqref{eq:lnB}). An event is taken as detectable if $\ln\mathcal{B} > \Lambda$, or equivalently if $p_\mathrm{posterior} \geq \xi$ (Eq.~\eqref{eq:posterior_odds}). $\Nyr$ then follows from the standard importance-sampling identity:
\begin{widetext}
\begin{equation}
  \Nyr(\Xi) = \int dz_S\;\dNdtdz(z_S)
         \int dz_L \int d\sigv\;
         \dtaudzdv(z_L,z_S,\sigv)\;
         \Pmicro(z_L,z_S,\sigv;\,\Xi),
  \label{eq:master}
\end{equation}
\end{widetext}
where $\dNdtdz$ is the intrinsic rate of BBH mergers per unit source redshift (Eq.~\eqref{eq:dNdz}), counting all mergers with no detection probability applied, $\dtaudzdv$ is the differential strong-lensing rate kernel (Eq.~\eqref{eq:kernel}), and $\Pmicro$ is the probability that a microlensed macro-image satisfies a chosen detection criterion $\Xi$. We evaluate Eq.~\eqref{eq:master} for $\Xi = \{\ln\mathcal{B} > \Lambda\}$ (Eq.~\eqref{eq:lnB}) and, equivalently reparametrised, $\Xi = \{p_\mathrm{posterior} \geq \xi\}$ (Eq.~\eqref{eq:posterior_odds}). In practice we estimate this as $\Nyr(\Xi) \approx W_\mathrm{raw}\,\overline{\mathbb{1}[\Xi\ \mathrm{satisfied}]}$, where $\mathbb{1}[\Xi\ \mathrm{satisfied}]$ is the indicator function (1 if the event satisfies $\Xi$, 0 otherwise), $W_\mathrm{raw}$ is the pre-normalisation weight of the $(z_S, z_L, \sigv)$ sampling distribution, and the overline denotes the mean taken over all $n_\mathrm{events}$ draws. Detection enters only through this indicator, which requires SNR$\,\geq 8$ for each image used and the criterion $\Xi$ to be met. $W_\mathrm{raw}$ is therefore the rate of all strongly lensed mergers, detectable or not, and the mean includes the draws that the SIE$+$shear solve does not multiply image (35 of 1000) and those whose images fall below SNR$\,=8$, all of which contribute zero.

\subsection{Microlensing Probability}

We evaluate $\Pmicro$ directly, per sampled event, over the full $n_\mathrm{events}$ importance-sampled catalogue.

\paragraph{Macro-lens geometry.}
For each sampled event, the normalised source radius $u = |\boldsymbol\beta|/\thetaE \in [0.05,\,0.95]$ is drawn area-uniformly with a random azimuth. Image positions, magnifications, and Morse indices for the singular isothermal ellipsoid plus external shear (SIE$+$shear) lens model (\hyperref[sec:appendix_galpop]{Appendix C}) are computed via the EPL$+$shear lens-equation solver of the \texttt{ler} package~\cite{ler2025}. The SIE$+$shear lens produces four images when the source lies inside the inner caustic, two when it lies outside it but within the multiply imaged region, and one otherwise (35 of the 1000 draws). $\approx\!5\%$ of realisations are quad configurations for the drawn axis-ratio distribution, yielding each image's type (minimum or saddle-point), position, and magnification, from which the images used for detection are selected (\emph{Sibling-image confirmation}, above). The physical radius of an image from the lens centre is $r_{\rm img} = |\boldsymbol\theta_{\rm img}|\,\xiE^{\rm macro}$, where $|\boldsymbol\theta_{\rm img}|$ is the image's angular distance from the lens centre in units of $\thetaE$ and $\xiE^{\rm macro} = \DL\,\thetaE$ is the macro-lens Einstein radius in the lens plane. At that position we take the macro-lens convergence to be the isothermal value $\kappa = \xiE^{\rm macro}/(2r_{\rm img})$ and the shear magnitude to be $\gamma = (\kappa^2 + \gamma_1^2 + \gamma_2^2)^{1/2}$, the isothermal shear (equal to $\kappa$) combined in quadrature with the external shear, giving the first two of the three $(\kappa, \gamma, \kappa_\star)$ inputs to the exact Kirchhoff evaluation defined above. The third, $\kappa_\star$, is the stellar surface density at $r_{\rm img}$ in units of the critical surface density, capped at $\kappa$ (\hyperref[sec:appendix_stellar]{Appendix D}). Each image's matched-filter SNR is $\rho_i = \sqrt{\mu_i}\,\rho_\mathrm{unl}(\zS)$, where $\rho_\mathrm{unl}(\zS)$ is the mass-averaged SNR of an unmagnified BBH for ET (10\,km), computed from a waveform cache built at each event's own source redshift $\zS$ with the BBH component masses redshifted to the detector frame ($M_\mathrm{det} = M_\mathrm{source}(1+\zS)$) and evaluated at the true luminosity distance $\DL(\zS)$. This per-image SNR sets both the SNR$\geq$8 selection and $\ln\mathcal{B}$ (Eq.~\eqref{eq:lnB}).

\paragraph{Detection fraction.}
Given $(\kappa, \gamma, \kappa_\star, \zL)$ from the macro-lens and stellar-field steps, $|F_\mathrm{micro}(f)|^2$ is computed directly for this event by evaluating the Kirchhoff integral (defined above) at these values, giving a first-principles treatment of macro-micro coupling with no interpolation. The mismatch statistic $\mathcal{M}_\mathrm{mismatch}$ (Eq.~\eqref{eq:mismatch_match}) is computed for each of the $N_\mathrm{mass} = 50$ pre-cached BBH waveform integrals (drawn from the BBH mass function of \hyperref[sec:appendix_bbh]{Appendix B}), all using the same Kirchhoff realisation, and averaged over the mass samples. The Laplace log-Bayes factor (Eq.~\eqref{eq:lnB}) is then evaluated once per image as $\ln\mathcal{B} = \langle\mathcal{M}_\mathrm{mismatch}\rangle\,\rho_i^2$, with $\rho_i = \sqrt{\mu_i}\,\rho_\mathrm{unl}(\zS)$ built from the mass-averaged unlensed SNR (\emph{Macro-lens geometry}, above). The full integral~\eqref{eq:master} is evaluated over $n_\mathrm{events}=1000$ importance-sampled events. Each event's macro-lens solve and Kirchhoff evaluation are independent.


\section{Results}\label{sec:results}

\begin{figure}[h]
    \includegraphics[width=\columnwidth]{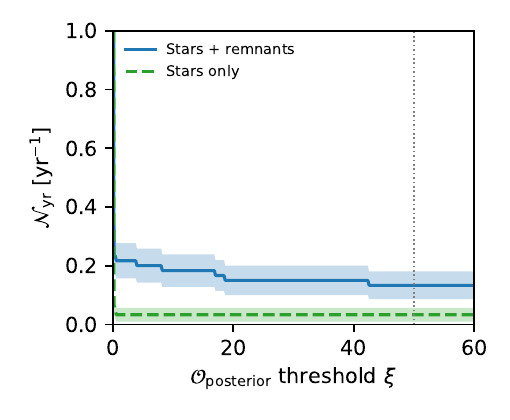}
    \caption{\label{fig:rate_posterior_single}%
        Expected single-image microlensing event rate $\Nyr$ as a function of
        the posterior-odds threshold $\xi$ (Eq.~\eqref{eq:posterior_odds}), for
        both the stars-only and stars+remnants microlens populations (ET,
        per-event $\rho_i$). The vertical dotted line marks the headline threshold
        $\xi = 50$. The shaded bands show the statistical uncertainty from the
        finite number of processed events.
    }
\end{figure}

\begin{figure}[h]
    \includegraphics[width=\columnwidth]{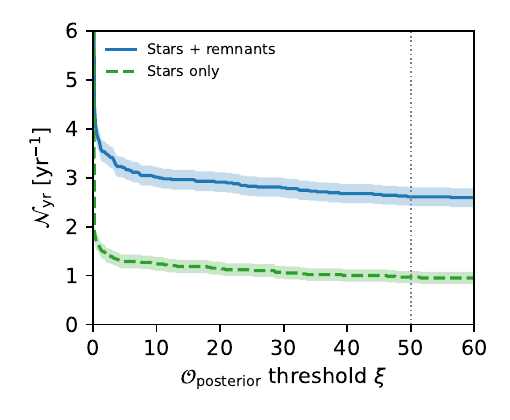}
    \caption{\label{fig:rate_posterior_double}%
        As Fig.~\ref{fig:rate_posterior_single}, but for two-image (sibling-confirmed) events, where the posterior odds combine both images' own mismatch-based Bayes factors (Eq.~\eqref{eq:two_image_lnB}). Requiring both images independently SNR$\geq$8 selects for the highest-magnification, closest-to-caustic events, where stellar-field distortion is strongest: The two-image rate is more than an order of magnitude above the single-image rate at the headline threshold (Table~\ref{tab:posterior_rates}), despite both populations still declining steeply with $\xi$. As in the $\ln\mathcal{B}$ threshold sweep of the Supplemental Material~\cite{SupplementalMaterial}, the stars-only population thins out more steeply than stars+remnants, consistent with the remnant population's larger per-event waveform mismatch. The vertical dotted line marks the headline threshold $\xi = 50$.
    }
\end{figure}

We estimate Einstein Telescope will detect around $0.03$ (approximately $0.97$)
single-image (two-image) microlensing detections per year for a stars-only
embedded microlensing population (where posterior odds are fifty or
above), and $0.13$ (approximately $2.61$) for a stars+remnants embedded
microlensing population (Figs.~\ref{fig:rate_posterior_single}
and~\ref{fig:rate_posterior_double}, see Table~\ref{tab:posterior_rates}).

In the Einstein Telescope era, gravitational-wave detections will be much more abundant than they are now. Around $6.2\times10^4$ BBH mergers occur per year out to $\zS = 3.5$, and around one in 3700 of those are strongly lensed (cf.\ an independent forecast of comparable order~\cite{Wierda2021BeyondThe}). We expect around one in $62000$ (stars only) or one in $22700$ (stars+remnants) of \emph{all} these mergers ($\sim0.0016\%$ and $\sim0.0044\%$ respectively) to show observable microlensing signatures at this same threshold.

Combining both the single- and two-image channels, we expect a modest fraction of strongly-lensed events to additionally show observable embedded microlensing: $6.0\%$ (stars only) to $16.4\%$ (stars+remnants) of the strongly-lensed rate clears the same posterior-odds threshold (Table~\ref{tab:posterior_rates}). This is of the same order as the $>10\%$ of strongly lensed signals that Shan et al.~\cite{Shan:2023ngi} forecast to be identifiable through microlensing interference with a Cosmic Explorer network, although the detector, lens model, and detection criterion differ.

\begin{table}[h]
\caption{\label{tab:posterior_rates}%
Expected embedded microlensing rate $\Nyr$ at ET at the headline
posterior-odds threshold $p_\mathrm{posterior} \geq 50$
(Eq.~\eqref{eq:posterior_odds}), broken down by image multiplicity and
population variant, alongside the fractional rate (in parentheses) this
represents of the strongly-lensed rate $W_\mathrm{raw}$; see
Figs.~\ref{fig:rate_posterior_single} and~\ref{fig:rate_posterior_double}.}
\begin{ruledtabular}
\begin{tabular}{lcc}
  & Stars only & Stars+remnants \\
  \hline
  Single-image & $0.03\,\mathrm{yr}^{-1}$ ($0.2\%$) & $0.13\,\mathrm{yr}^{-1}$ ($0.8\%$) \\
  Two-image & $0.97\,\mathrm{yr}^{-1}$ ($5.8\%$) & $2.61\,\mathrm{yr}^{-1}$ ($15.6\%$) \\
  Total & $1.00\,\mathrm{yr}^{-1}$ ($6.0\%$) & $2.74\,\mathrm{yr}^{-1}$ ($16.4\%$) \\
\end{tabular}
\end{ruledtabular}
\end{table}

\section{Conclusions}

Based on our results in this work, a sufficiently high fraction of strong
lensing events ($6.0\%$--$16.4\%$, Table~\ref{tab:posterior_rates}) will contain
microlensing signatures/effects on the waveform that microlensing should be
routinely considered when analysing strongly-lensed candidates at ET, rather
than dismissed as a rare edge case. With
this forecast in mind, it will become critical to
develop further the tools to identify microlensing signatures in an era
where detector data involves thousands of signals with varying levels of
degeneracies. This work is a continuing line of work toward preparing for
this era, and has built on many informative studies in the past in this
research direction~\cite{Lai2018DiscoveringIntermediateMass,
Hannuksela2019, Cheung2021, Seo2022ImprovingDetection,
Seo2025ResidualTest}.

\begin{acknowledgments}
\paragraph{Acknowledgments.}
The authors would like to thank Samuel Lange for useful discussions on posterior probability, as well as Xikai Shan, for useful discussion and guidance regarding the implementation of the \texttt{WaveDiffraction} code.
\end{acknowledgments}

\paragraph{Data availability.} All input data used in this work are publicly available: the GWTC-5 BBH mass-function and merger-rate parameters~\cite{Abbott2026pop}, the ET 10\,km triangle noise curve of Branchesi et al.~\cite{Branchesi2023}, and the published galaxy, star-formation, cosmological and stellar-evolution parameters cited in the text. The data generated in this study (the simulated lens catalogue, Kirchhoff transfer functions, mismatches and Bayes factors) and the code used to produce them are not publicly available; they are available from the authors upon reasonable request.

\bibliography{refs}

@article{Hogg1999,
  author = {Hogg, D. W.},
  title = {Distance measures in cosmology},
  journal = {arXiv},
  archiveprefix = {arXiv},
  eprint = {astro-ph/9905116},
  year = {1999}
}

@article{Nakamura1999,
  author = {Nakamura, T. T. and Deguchi, S.},
  title = {Wave Optics in Gravitational Lensing},
  journal = {Prog.\ Theor.\ Phys.\ Suppl.},
  doi = {10.1143/PTPS.133.137},
  year = {1999},
  pages = {137},
  volume = {133}
}

@article{Holder2003,
  author = {Holder, G. P. and Schechter, P. L.},
  title = {External Shear in Quadruply Imaged Lens Systems},
  journal = {ApJ},
  doi = {10.1086/374688},
  year = {2003},
  pages = {688},
  volume = {589}
}

@article{Choi2007,
  author = {Choi, Y.-Y. and Park, C. and Vogeley, M. S.},
  title = {Internal and Collective Properties of Galaxies in the Sloan Digital Sky Survey},
  journal = {ApJ},
  doi = {10.1086/511060},
  year = {2007},
  pages = {884},
  volume = {658}
}

@article{Cornish2007,
  author = {Cornish, Neil J. and Littenberg, Tyson B.},
  title = {Tests of {Bayesian} Model Selection Techniques for Gravitational
             Wave Astronomy},
  journal = {Phys.\ Rev.\ D},
  doi = {10.1103/PhysRevD.76.083006},
  year = {2007},
  pages = {083006},
  volume = {76}
}

@article{Kalirai2008,
  author = {Kalirai, J. S. and others},
  title = {The Initial-Final Mass Relation: Direct Constraints at the Low-Mass End},
  journal = {ApJ},
  doi = {10.1086/527028},
  year = {2008},
  pages = {594},
  volume = {676}
}

@article{HydeBernardi2009,
  author = {Hyde, J. B. and Bernardi, M.},
  title = {Curvature in the scaling relations of early-type galaxies},
  journal = {MNRAS},
  doi = {10.1111/j.1365-2966.2009.14445.x},
  year = {2009},
  pages = {1978},
  volume = {394}
}

@article{Auger2010,
  author = {Auger, M. W. and Treu, T. and Bolton, A. S. and Gavazzi, R. and Koopmans, L. V. E. and Marshall, P. J. and Moustakas, L. A. and Burles, S.},
  title = {The Sloan Lens ACS Survey. X. Stellar, Dynamical, and Total Mass Correlations of Massive Early-type Galaxies},
  journal = {Astrophys. J.},
  archiveprefix = {arXiv},
  eprint = {1007.2880},
  primaryclass = {astro-ph.CO},
  doi = {10.1088/0004-637X/724/1/511},
  year = {2010},
  pages = {511--525},
  volume = {724}
}

@article{ETdesign2010,
  author = {Punturo, M. and others},
  title = {The {Einstein Telescope}: a third-generation gravitational wave observatory},
  journal = {Class.\ Quantum Grav.},
  doi = {10.1088/0264-9381/27/19/194002},
  year = {2010},
  pages = {194002},
  volume = {27}
}

@article{Fryer2012,
  author = {Fryer, C. L. and others},
  title = {Compact Remnant Mass Function: Dependence on the Explosion Mechanism and Metallicity},
  journal = {ApJ},
  doi = {10.1088/0004-637X/749/1/91},
  year = {2012},
  pages = {91},
  volume = {749}
}

@article{Vallisneri2012,
  author = {Vallisneri, Michele},
  title = {Testing general relativity with gravitational waves: a reality check},
  journal = {Phys.\ Rev.\ D},
  doi = {10.1103/PhysRevD.86.082001},
  year = {2012},
  pages = {082001},
  volume = {86}
}

@article{DelPozzo2014,
  author = {Del Pozzo, Walter and Grover, Katherine and Mandel, Ilya and Vecchio, Alberto},
  title = {Testing general relativity with compact coalescing binaries: comparing
             exact and predictive methods to compute the Bayes factor},
  journal = {Class.\ Quantum Grav.},
  archiveprefix = {arXiv},
  eprint = {1408.2356},
  year = {2014},
  pages = {205006},
  volume = {31}
}

@article{MadauDickinson2014,
  author = {Madau, P. and Dickinson, M.},
  title = {Cosmic Star-Formation History},
  journal = {ARA\&A},
  doi = {10.1146/annurev-astro-081811-125615},
  year = {2014},
  pages = {415},
  volume = {52}
}

@article{Abbott2016,
  author = {Abbott, B. P. and others},
  title = {Observation of Gravitational Waves from a Binary Black Hole Merger},
  journal = {Phys.\ Rev.\ Lett.},
  doi = {10.1103/PhysRevLett.116.061102},
  year = {2016},
  pages = {061102},
  volume = {116}
}

@article{Lai2018DiscoveringIntermediateMass,
  author = {Lai, Kwun-Hang and Hannuksela, Otto A. and Herrera-Mart{\'\i}n, Antonio and Diego, Jose M. and Broadhurst, Tom and Li, Tjonnie G. F.},
  title = {Discovering intermediate-mass black hole lenses through gravitational wave lensing},
  journal = {Phys. Rev. D},
  archiveprefix = {arXiv},
  eprint = {1801.07840},
  primaryclass = {gr-qc},
  doi = {10.1103/PhysRevD.98.083005},
  year = {2018},
  number = {8},
  pages = {083005},
  volume = {98}
}

@article{Oguri2018,
  author = {Oguri, Masamune},
  title = {Effect of gravitational lensing on the distribution of gravitational waves from distant binary black hole mergers},
  journal = {Mon. Not. Roy. Astron. Soc.},
  archiveprefix = {arXiv},
  eprint = {1807.02584},
  primaryclass = {astro-ph.CO},
  doi = {10.1093/mnras/sty2145},
  year = {2018},
  number = {3},
  pages = {3842--3855},
  volume = {480}
}

@article{Diego2019,
  author = {Diego, J. M. and Hannuksela, O. A. and Kelly, P. L. and Broadhurst, T. and Kim, K. and Li, T. G. F. and Smoot, G. F. and Pagano, G.},
  title = {Observational signatures of microlensing in gravitational waves at LIGO/Virgo frequencies},
  journal = {Astron. Astrophys.},
  archiveprefix = {arXiv},
  eprint = {1903.04513},
  primaryclass = {astro-ph.CO},
  doi = {10.1051/0004-6361/201935490},
  year = {2019},
  pages = {A130},
  volume = {627}
}

@article{Hannuksela2019,
  author = {Hannuksela, O. A. and others},
  title = {Search for Gravitational Lensing Signatures in {LIGO-Virgo} Binary Black Hole Events},
  journal = {ApJL},
  doi = {10.3847/2041-8213/ab0c0f},
  year = {2019},
  pages = {L2},
  volume = {874}
}

@article{Planck2018,
  author = {Aghanim, N. and others},
  title = {{Planck} 2018 results. {VI}. Cosmological parameters},
  journal = {A\&A},
  doi = {10.1051/0004-6361/201833910},
  year = {2020},
  pages = {A6},
  volume = {641}
}

@article{Cheung2021,
  author = {Cheung, Mark H. Y. and Gais, Joseph and Hannuksela, Otto A. and Li, Tjonnie G. F.},
  title = {Stellar-mass microlensing of gravitational waves},
  journal = {Mon. Not. Roy. Astron. Soc.},
  archiveprefix = {arXiv},
  eprint = {2012.07800},
  primaryclass = {astro-ph.HE},
  doi = {10.1093/mnras/stab579},
  year = {2021},
  number = {3},
  pages = {3326--3336},
  volume = {503}
}

@article{Mishra2021,
  author = {Mishra, Anuj and Meena, Ashish Kumar and More, Anupreeta and Bose, Sukanta and Bagla, Jasjeet Singh},
  title = {{Gravitational lensing of gravitational waves: effect of microlens population in lensing galaxies}},
  journal = {Mon. Not. Roy. Astron. Soc.},
  archiveprefix = {arXiv},
  eprint = {2102.03946},
  primaryclass = {astro-ph.CO},
  doi = {10.1093/mnras/stab2875},
  year = {2021},
  number = {4},
  pages = {4869--4886},
  volume = {508}
}

@article{Wang2021,
  author = {Wang, Yijun and Lo, Rico K. L. and Li, Alvin K. Y. and Chen, Yanbei},
  title = {Identifying Type II Strongly Lensed Gravitational-Wave Images in
             Third-Generation Gravitational-Wave Detectors},
  journal = {Phys.\ Rev.\ D},
  doi = {10.1103/PhysRevD.103.104055},
  year = {2021},
  pages = {104055},
  volume = {103}
}

@article{Wierda2021BeyondThe,
  author = {Wierda, A. Renske A. C. and Wempe, Ewoud and Hannuksela, Otto A. and Koopmans, L. {\'e}on V. E. and Van Den Broeck, Chris},
  title = {Beyond the Detector Horizon: Forecasting Gravitational-Wave Strong Lensing},
  journal = {Astrophys. J.},
  archiveprefix = {arXiv},
  eprint = {2106.06303},
  primaryclass = {astro-ph.HE},
  doi = {10.3847/1538-4357/ac1bb4},
  year = {2021},
  number = {2},
  pages = {154},
  volume = {921}
}

@article{Meena:2022unp,
  author = {Meena, Ashish Kumar and Mishra, Anuj and More, Anupreeta and Bose, Sukanta and Bagla, Jasjeet Singh},
  title = {{Gravitational lensing of gravitational waves: Probability of microlensing in galaxy-scale lens population}},
  journal = {Mon. Not. Roy. Astron. Soc.},
  archiveprefix = {arXiv},
  eprint = {2205.05409},
  primaryclass = {astro-ph.GA},
  doi = {10.1093/mnras/stac2721},
  year = {2022},
  number = {1},
  pages = {872--884},
  volume = {517}
}

@article{Seo2022ImprovingDetection,
  author = {Seo, Eungwang and Hannuksela, Otto A. and Li, Tjonnie G. F.},
  title = {Improving Detection of Gravitational-wave Microlensing Using Repeated Signals Induced by Strong Lensing},
  journal = {Astrophys. J.},
  archiveprefix = {arXiv},
  eprint = {2110.03308},
  primaryclass = {astro-ph.HE},
  doi = {10.3847/1538-4357/ac6dea},
  year = {2022},
  number = {1},
  pages = {50},
  volume = {932}
}

@article{Branchesi2023,
  author = {Branchesi, Marica and others},
  title = {Science with the Einstein Telescope: a comparison of different designs},
  journal = {JCAP},
  archiveprefix = {arXiv},
  eprint = {2303.15923},
  primaryclass = {gr-qc},
  doi = {10.1088/1475-7516/2023/07/068},
  year = {2023},
  pages = {068},
  reportnumber = {ET-0084A-23},
  volume = {07}
}

@article{Shan:2022xfx,
  author = {Shan, Xikai and Li, Guoliang and Chen, Xuechun and Zheng, Wenwen and Zhao, Wen},
  title = {{Wave effect of gravitational waves intersected with a microlens field: A new algorithm and supplementary study}},
  journal = {Sci. China Phys. Mech. Astron.},
  archiveprefix = {arXiv},
  eprint = {2208.13566},
  primaryclass = {astro-ph.CO},
  doi = {10.1007/s11433-022-1985-3},
  year = {2023},
  number = {3},
  pages = {239511},
  volume = {66}
}

@article{Yeung2023DetectabilityOf,
  author = {Yeung, Simon M. C. and Cheung, Mark H. Y. and Seo, Eungwang and Gais, Joseph A. J. and Hannuksela, Otto A. and Li, Tjonnie G. F.},
  title = {Detectability of microlensed gravitational waves},
  journal = {Mon. Not. Roy. Astron. Soc.},
  archiveprefix = {arXiv},
  eprint = {2112.07635},
  primaryclass = {gr-qc},
  doi = {10.1093/mnras/stad2772},
  year = {2023},
  number = {2},
  pages = {2230--2240},
  volume = {526}
}

@software{ler2025,
  author = {Phurailatpam, H. and others},
  title = {\texttt{ler}: Lensed and unlensed event rates for gravitational-wave detectors},
  url = {https://github.com/hemantaph/ler},
  year = {2025}
}

@article{Shan:2023ngi,
  author = {Shan, Xikai and Hu, Bin and Chen, Xuechun and Cai, Rong-Gen},
  title = {{An interference-based method for the detection of strongly lensed gravitational waves}},
  journal = {Nature Astron.},
  archiveprefix = {arXiv},
  eprint = {2301.06117},
  primaryclass = {astro-ph.IM},
  doi = {10.1038/s41550-025-02519-5},
  year = {2025},
  number = {6},
  pages = {916--924},
  volume = {9}
}

@article{Seo2025ResidualTest,
  author = {Seo, Eungwang and Shan, Xikai and Janquart, Justin and Hannuksela, Otto A. and Hendry, Martin A. and Hu, Bin},
  title = {Residual Test to Search for Microlensing Signatures in Strongly Lensed Gravitational Wave Signals},
  journal = {Astrophys. J.},
  archiveprefix = {arXiv},
  eprint = {2503.02186},
  primaryclass = {gr-qc},
  doi = {10.3847/1538-4357/ade4bf},
  year = {2025},
  number = {2},
  pages = {159},
  volume = {988}
}

@article{Shan2025GW231123A,
  author = {Shan, Xikai and Yang, Huan and Mao, Shude},
  title = {How significant is the lensing interpretation of GW231123?},
  journal = {Phys. Rev. D},
  archiveprefix = {arXiv},
  eprint = {2512.19118},
  primaryclass = {astro-ph.GA},
  doi = {10.1103/y6p7-h7zw},
  year = {2026},
  number = {12},
  pages = {123532},
  volume = {114},
  reportnumber = {LIGO document P2500747}
}

@article{Shan2025WaveEffect,
  author = {Shan, Xikai and Li, Guoliang and Chen, Xuechun and Zhao, Wen and Hu, Bin and Mao, Shude},
  title = {Wave effect of gravitational waves intersected with a microlens field II: An adaptive hierarchical tree algorithm and population study},
  journal = {Sci. China Phys. Mech. Astron.},
  archiveprefix = {arXiv},
  eprint = {2409.06747},
  primaryclass = {astro-ph.IM},
  doi = {10.1007/s11433-024-2502-1},
  year = {2025},
  number = {1},
  pages = {219512},
  volume = {68}
}

@article{LIGOScientific:2026wfs,
  author = {Abac, A. G. and others},
  title = {{GWTC-5.0: Observations from the Second Part of the Fourth LIGO-Virgo-KAGRA Observing Run and Updates to the Gravitational-Wave Transient Catalog}},
  journal = {arXiv},
  archiveprefix = {arXiv},
  eprint = {2605.27225},
  primaryclass = {gr-qc},
  year = {2026},
  month = {5},
  collaboration = {LIGO Scientific, VIRGO, KAGRA},
  reportnumber = {LIGO-P2600152}
}

@article{Abbott2026pop,
  author = {Abac, A. G. and others},
  title = {GWTC-5.0: Population Properties of Merging Compact Binaries},
  journal = {arXiv},
  archiveprefix = {arXiv},
  eprint = {2605.27226},
  primaryclass = {astro-ph.HE},
  year = {2026},
  month = {5},
  collaboration = {LIGO Scientific, VIRGO, KAGRA},
  reportnumber = {LIGO-P2600045}
}

@article{Barsode2026LensingNot,
  author = {Barsode, Ankur and Maity, Koustav N. and Ajith, Parameswaran},
  title = {Lensing, Not Luck! Detection Prospects of Strongly Lensed Gravitational Waves},
  journal = {Astrophys. J.},
  archiveprefix = {arXiv},
  eprint = {2510.23238},
  primaryclass = {gr-qc},
  doi = {10.3847/1538-4357/ae38c1},
  year = {2026},
  number = {2},
  pages = {294},
  volume = {998}
}

@article{ZumalacShah2026,
  author = {Zumalac{\'a}rregui, Miguel and Shan, Xikai},
  title = {Effective description of lensed gravitational waves diffracted by stellar fields},
  journal = {arXiv},
  archiveprefix = {arXiv},
  eprint = {2606.17765},
  primaryclass = {astro-ph.HE},
  year = {2026},
  month = {6}
}

@article{Chakraborty2026GW231123,
  author = {Chakraborty, Aniruddha and Mukherjee, Suvodip},
  title = {The First Model-independent Upper Bound on Microlensing Signature of the Highest-mass Binary Black Hole Event GW231123},
  journal = {Astrophys. J.},
  archiveprefix = {arXiv},
  eprint = {2512.19077},
  primaryclass = {gr-qc},
  year = {2026},
  number = {1},
  pages = {20},
  volume = {1003}
}

@article{Gholap2026TemplateBank,
  author = {Gholap, Sudhir and Dhurandhar, Sanjeev V. and Kapadia, Shasvath J.},
  title = {A product template bank to search for compact binary coalescences microlensed by isolated point mass lenses},
  journal = {arXiv},
  archiveprefix = {arXiv},
  eprint = {2607.20661},
  primaryclass = {gr-qc},
  year = {2026}
}

@article{Deka2026ImpactOf,
  author = {Deka, Uddeepta and Ganguly, Apratim and Bhattacharyya, Soham and Ajith, Parameswaran},
  title = {Impact of the Host Galaxy on the Search for Gravitational-Wave Microlensing by Compact Objects},
  journal = {arXiv},
  archiveprefix = {arXiv},
  eprint = {2609.16990},
  primaryclass = {gr-qc},
  year = {2026}
}

@article{Goyal2026AcrossThe,
  author = {Goyal, Srashti and Villarrubia-Rojo, Hector and Zumalac{\'a}rregui, Miguel},
  title = {Across the Universe: GW231123 as a Magnified and Diffracted Black Hole Merger},
  journal = {Astrophys. J. Lett.},
  archiveprefix = {arXiv},
  eprint = {2512.17631},
  primaryclass = {astro-ph.GA},
  doi = {10.3847/2041-8213/ae93b1},
  year = {2026},
  number = {1},
  pages = {L12},
  volume = {1008}
}

@article{ChangRefsdal1979,
  author = {Chang, K. and Refsdal, S.},
  title = {Flux variations of QSO 0957+561 A, B and image splitting by stars near the light path},
  journal = {Nature},
  doi = {10.1038/282561a0},
  year = {1979},
  pages = {561--564},
  volume = {282}
}

@article{ChangRefsdal1984,
  author = {Chang, K. and Refsdal, S.},
  title = {Star disturbances in gravitational lens galaxies},
  journal = {Astron. Astrophys.},
  year = {1984},
  pages = {168--178},
  volume = {132}
}

@misc{SupplementalMaterial,
  note = {See Supplemental Material at [URL will be inserted by publisher] for the detection rate as a function of the log-Bayes-factor threshold $\Lambda$ and for the ET noise curve used in this work.}
}

\appendix
\section{End Matter}
\subsection{A. Derivation of the Detection Statistic}
\label{sec:appendix_lnb}

This appendix gives the full derivation of $\ln\mathcal{B}$ (Eq.~\eqref{eq:lnB}) sketched in the main text.

For two hypotheses, lensed ($H_L$) and unlensed ($H_U$), sharing the same
waveform parameters $\theta$ (masses, distance, sky location, etc.) and
Gaussian noise with PSD $\Sn$, the Bayes factor is the ratio of their
evidences,
\begin{equation}
  \mathcal{B} = \frac{Z_L}{Z_U} = \frac{\int \mathcal{L}(d\,|\,\theta, H_L)\,\pi(\theta)\,d\theta}
                                       {\int \mathcal{L}(d\,|\,\theta, H_U)\,\pi(\theta)\,d\theta}.
  \label{eq:evidence}
\end{equation}
These integrals are generally intractable and are approximated by Laplace's
method; expanding $\ln\mathcal{L}$ to second order around its
maximum-likelihood point $\hat\theta$ and integrating the resulting Gaussian
gives
\begin{equation}
  \ln Z \approx \ln\mathcal{L}(d\,|\,\hat\theta)
    + \underbrace{\tfrac12\ln\!\left[(2\pi)^k\det\Gamma^{-1}\right] + \ln\pi(\hat\theta)}_{\text{Occam factor}},
  \label{eq:laplace}
\end{equation}
where $k$ is the number of free parameters and $\Gamma$ is the Fisher
information matrix at $\hat\theta$. The Occam factor penalises models with
more free parameters or broader priors, since such models can fit noise more
easily and so are disfavoured unless the extra freedom is genuinely needed by
the data.

Computing the Occam factor in Eq.~\eqref{eq:laplace} exactly would require
the Fisher matrix $\Gamma$ evaluated in the presence of the microlensing
parameters $(\kappa,\gamma,\kappa_\star)$, which is not tractable for the
exact per-event pipeline used here. Instead we follow the treatment of
Cornish \& Littenberg~(2007)~\cite{Cornish2007} and Vallisneri~(2012)~\cite{Vallisneri2012},
validated against exact numerical evidence calculations by Del~Pozzo et al.~(2014)~\cite{DelPozzo2014},
as applied to lensed gravitational waves by Wang et al.~(2021)~\cite{Wang2021}.
Writing $\hat\theta_L$, $\hat\theta_U$ for the maximum-likelihood points of
$H_L$ and $H_U$ and applying Eq.~\eqref{eq:laplace} to each, the log-Bayes
factor splits exactly into a likelihood-ratio piece and an Occam piece,
\begin{equation}
  \ln\mathcal{B} \approx
    \underbrace{\ln\frac{\mathcal{L}(d\,|\,\hat\theta_L,H_L)}{\mathcal{L}(d\,|\,\hat\theta_U,H_U)}}_{\text{likelihood ratio}}
    \;+\;
    \underbrace{\ln\frac{\sigma_L}{\sigma_U}}_{\text{Occam term}},
  \label{eq:laplace_split}
\end{equation}
where $\sigma_{L,U}\propto\sqrt{\det\Gamma_{L,U}^{-1}}$ are the Occam-factor
posterior widths of Eq.~\eqref{eq:laplace} for each hypothesis, and the
prior ratio $\pi(\hat\theta_L)/\pi(\hat\theta_U)$ cancels because $H_L$ and
$H_U$ share approximately the same priors on their common waveform parameters. For a
lensed signal $z(f)=F_\mathrm{total}(f)\,h(f)$ evaluated against the
best-fit unlensed template $h(f)$, the likelihood-ratio term reduces to
$\mathcal{M}_\mathrm{mismatch}\,\rho^2$, the leading term already quoted in
Eq.~\eqref{eq:lnB}.

The Occam term requires more care, since $H_L$ is a genuinely larger model than $H_U$: It carries three extra microlensing parameters $(\kappa,\gamma,\kappa_\star)$ that $H_U$ does not. If these were fit to the data, as they would be in a real search where the microlensing parameters of a candidate event are unknown, the standard large-sample penalty $\sim\tfrac12\Delta D\ln N$ (the same expansion underlying the Bayesian information criterion) with $\Delta D\approx3$ and ET's in-band sample size $N\sim7\times10^4$ (bandwidth ${\sim}240\,\text{Hz}$ over the ${\sim}300\,\text{s}$ duration of a fiducial $7.8\,\Msun$ chirp-mass signal above $f_\mathrm{low}=5\,\text{Hz}$) gives an Occam penalty of order $-17$, not a small correction. In the pipeline used here, however, $(\kappa,\gamma,\kappa_\star)$ are never fit, but are read directly from the simulated population and used to construct the injected waveform (the rate-calculation pipeline, above). Thus, there is no fitting freedom over them. As such we take this penalty to not apply to the forecast rate computed in this work, though in an observational scenario this factor could not be neglected without biasing the results. We leave a more thorough treatment of the Occam factor to a more expansive future work whose goal is to set up an embedded microlensing detection pipeline to be used during an observing run.

A smaller residual Occam contribution from the parameters $H_L$ and $H_U$
do share (masses, distance, sky location) remains in principle, but
estimating it exactly requires the same intractable Fisher matrix noted
above; we do not attempt to estimate it and simply drop it, leaving
$\ln\mathcal{B} \approx \mathcal{M}_\mathrm{mismatch}\,\rho^2$ (Eq.~\eqref{eq:lnB})
as the operative approximation used throughout this work. This is not an
exact treatment, but given that the one Occam contribution we \emph{can}
estimate does not apply to this fixed-injection forecast, and the other is
not tractable to estimate at all, it is the most defensible approximation
available for this limited study.

For context, applying this penalty once per image despite its inapplicability here would reduce the headline rate (Table~\ref{tab:posterior_rates}) to $0.15\,\mathrm{yr}^{-1}$ for the stars-only population and $0.64\,\mathrm{yr}^{-1}$ for the stars+remnants population. Despite this reduction, the remaining rate is still significant enough to warrant consideration of microlensing when analysing strongly-lensed signals.

\subsection{B. BBH Population}
\label{sec:appendix_bbh}

\paragraph{Mass function.} Because the matched-filter SNR $\rho$ and mismatch $\mathcal{M}_\mathrm{mismatch}$ (Eq.~\eqref{eq:mismatch_match}) both depend on the waveform $h(f)$, the log-Bayes factor $\ln\mathcal{B}$ of the microlensed versus unlensed hypothesis (Eq.~\eqref{eq:lnB}) inherits a dependence on the BBH source-frame masses $(m_1, m_2)$. We marginalise over them by drawing $N_\mathrm{mass} = 50$ mass pairs from the broken power-law component of the GWTC-5 BBH mass model~\cite{Abbott2026pop}, omitting its Gaussian peaks:
\begin{equation}
  p(m_1) \propto S(m_1)
  \begin{cases}
    m_1^{-\alpha_1}, & m_\mathrm{min} \leq m_1 \leq m_b,\\
    m_b^{\alpha_2-\alpha_1}\,m_1^{-\alpha_2}, & m_b < m_1 \leq m_\mathrm{max},
  \end{cases}
  \label{eq:mass_function}
\end{equation}
with slopes $\alpha_1 = 1.5$ and $\alpha_2 = 5.4$, break mass $m_b = 37.5\,\Msun$, $m_\mathrm{min} = 3\,\Msun$, $m_\mathrm{max} = 100\,\Msun$, and a smooth low-mass taper $S(m) = [1 + e^{(m_\mathrm{min} - m)/\delta_m}]^{-1}$ with $\delta_m = 1\,\Msun$. The secondary mass follows from the mass ratio $q = m_2/m_1$, drawn from $p(q \mid m_1) \propto q^{\beta_q}$ on $m_\mathrm{min}/m_1 \leq q \leq 1$ with $\beta_q = 1$. We pre-compute the waveform integrals $|h(f)|^2/\Sn$ for each pair. For each lens field, the mismatch and the unlensed SNR are each averaged over these samples, and $\ln\mathcal{B}$ is evaluated once from the two averages.

\paragraph{Merger rate.} We take the BBH merger rate density to follow the Madau \& Dickinson~(2014)~\cite{MadauDickinson2014} (MD) star-formation rate density (SFRD), given by:
\begin{equation}
  \Rbbh(z) = R_\mathrm{ref}\,\frac{\SFRD(z)}{\SFRD(z_\mathrm{ref})},
  \label{eq:Rbbh}
\end{equation}
where
\begin{equation}
  \SFRD(z) = \frac{0.015\,(1+z)^{2.7}}{1 + [(1+z)/2.9]^{5.6}}
               \;\left[\Msun\,\mathrm{yr}^{-1}\,\mathrm{Mpc}^{-3}\right].
  \label{eq:sfrd}
\end{equation}
normalised to the GWTC-5 median at the LVK reference redshift: $R_\mathrm{ref} = 30.4\,\text{Gpc}^{-3}\,\text{yr}^{-1}$ at $z_\mathrm{ref} = 0.2$~\cite{Abbott2026pop}. This work does not adopt the GWTC-5 power-law fit $\Rbbh \propto (1+z)^{2.5}$ for the redshift shape, as it is calibrated to $z \lesssim 1$ and over-predicts the rate by a factor ${\sim}9$ when extrapolated to $z=3.5$, this pipeline's own upper redshift bound; the MD SFRD, by contrast, is physically motivated to $z \sim 5$, covering the full volume where ET is sensitive.

The intrinsic merger rate per unit source redshift, counting all mergers regardless of detectability, is~\cite{Abbott2026pop}:
\begin{equation}
  \dNdtdz(z_S) = \Rbbh(z_S)\,\frac{dV_C}{dz_S}\,\frac{1}{1+z_S},
  \label{eq:dNdz}
\end{equation}
where $dV_C/dz_S$ is the comoving volume element in flat $\Lambda$CDM ($H_0 = 67.4\,\text{km/s/Mpc}$, $\Omega_m = 0.315$; Planck~2018~\cite{Planck2018}), and $(1+z_S)^{-1}$ converts source-frame to detector-frame time. The importance-sampling weight grid spans $z_S \in [0.2,\,3.5]$ with 15 linearly spaced nodes. The GWTC-5 90\% CI on $R_\mathrm{ref}$ ($25.0$--$36.9\,\text{Gpc}^{-3}\,\text{yr}^{-1}$)~\cite{Abbott2026pop} propagates as a $0.82\times$--$1.21\times$ scaling on $\Nyr$.

\subsection{C. Lens Galaxy Population and Lensing Kernel}
\label{sec:appendix_galpop}

Strong-lensing galaxies are modelled as singular isothermal ellipsoids (SIE; an elliptic power law with isothermal slope) plus external shear. The SIE Einstein radius $\thetaE = 4\pi(\sigv/c)^2\,\DLS/\DS$ coincides with the SIS expression, so the lensing kernel Eq.~\eqref{eq:kernel} is unchanged. Per-lens axis ratios are drawn as $q_\mathrm{L} \sim \mathcal{N}(0.70,\,0.16^2)$ truncated to $[0.2,1]$, calibrated to the strong-lensing early-type galaxy (ETG) morphology of~\cite{Choi2007}; external-shear components as $(\gamma_1,\gamma_2)\sim\mathcal{N}(0,\,0.05^2)$, consistent with line-of-sight shear in lensing surveys~\cite{Holder2003}. The galaxy population is described by the Choi et al.~(2007)~\cite{Choi2007} velocity dispersion function (VDF), fit to SDSS early-type galaxies:
\begin{equation}
  \phisv = \phi_\star
           \left(\frac{\sigv}{\sigma_\star}\right)^{\!\alpha}
           \exp\!\left[-\left(\frac{\sigv}{\sigma_\star}\right)^{\!\beta}\right]
           \frac{\beta}{\Gamma(\alpha/\beta)}\,\frac{1}{\sigv},
  \label{eq:VDF}
\end{equation}
with $\phi_\star = 8.0 \times 10^{-3}\,\mathrm{Mpc}^{-3}$, $\sigma_\star = 161\,\text{km/s}$, $\alpha = -1.08$, $\beta = 2.67$. Early-type galaxies dominate the strong-lensing population owing to their higher central concentrations, as confirmed by the SLACS lens sample~\cite{Auger2010}.

The differential strong-lensing rate kernel is:
\begin{equation}
  \dtaudzdv = \frac{16\pi^3}{c^3}\,\phisv\,\sigv^4\,
              \frac{D_C(\zL)^2\,D_A(z_{LS})^2}{H(\zL)\,D_A(\zS)^2},
  \label{eq:kernel}
\end{equation}
where $D_C(\zL) = D_A(\zL)(1+\zL)$ is the comoving distance to the lens~\cite{Hogg1999}. We take galaxy effective radius and the surface density at the effective radius to scale with velocity dispersion following Hyde \& Bernardi~(2009)~\cite{HydeBernardi2009}: $\Reff = 3\,\mathrm{kpc}\,(\sigv/220)^{1.5}$ and $\SigE = 3000\,\Msun\,\mathrm{pc}^{-2}\,(\sigv/220)$. The importance-sampling weight grid spans $\zL \in [0.05,\,0.85\,\zS]$ (8 uniform nodes per $\zS$) and $\sigv \in \{75, 125, 175, 225, 300, 400\}\,\text{km/s}$ (6 nodes, not uniformly spaced), with a proper per-node trapezoidal $d\sigv$ quadrature weight applied before sampling, since $\phisv$ is a density and not a pre-integrated probability mass.

\subsection{D. Stellar Field and Microlens Population}
\label{sec:appendix_stellar}

\paragraph{Stellar field.} The stellar surface density at the image position $r_{\rm img}$ is evaluated from a de~Vaucouleurs ($n=4$) S\'{e}rsic profile,
\begin{equation}
  \Sigma_\star(r) = \SigE\,\exp\!\left(-b_4
                   \left[\left(\frac{r}{\Reff}\right)^{1/4} - 1\right]\right),
\end{equation}
with $b_4 \approx 7.669$. The stellar convergence at the image is
\begin{equation}
  \kappa_\star = \frac{\Sigma_\star(r_{\rm img})}{\Sigma_{\rm crit}},
  \qquad
  \Sigma_{\rm crit} = \frac{c^2\,\DS}{4\pi G\,\DL\,\DLS},
  \label{eq:kappastar}
\end{equation}
clipped to $\kappa$ where required to keep the stellar fraction $f_\star \leq 1$. Stars are only one mass component of the total lens convergence $\kappa$, so $\kappa_\star$ can never physically exceed $\kappa$ itself. This $\kappa_\star$ is the third input to the evaluation of the Kirchhoff integral, Eq.~\eqref{eq:kirchhoff}. Equivalently, $\kappa_\star$ equals the Poisson mean number of microlenses projected within their own Einstein radii, $\lambda_N = \Sigma_\star(r_{\rm img})\,\pi\xi_{E,\mu}^2/\langle m\rangle$, where $\xi_{E,\mu} = \sqrt{4G\langle m\rangle\DL\DLS/(c^2\DS)}$ is the Einstein radius of a microlens of the mean microlens mass $\langle m\rangle$ (\emph{\hyperref[sec:kirchhoff]{Kirchhoff Diffraction Integral}}, above), the length unit of Eq.~\eqref{eq:fermat}.

\paragraph{Stellar population model.} Lens galaxies are modelled as old ETGs (age ${\sim}10\,\text{Gyr}$), in which all stars born above ${\sim}1.5\,\Msun$ have evolved off the main sequence. We compute two microlens population variants for direct comparison: A \emph{stars-only} baseline restricted to the surviving Chabrier-IMF main-sequence population ($M_\star < 1.5\,\Msun$), and a \emph{stars+remnants} population in which the same stellar convergence $\kappa_\star$ is shared between the surviving stars and the present-day remnants of the evolved population, mapped through an initial-to-final mass relation (Kalirai et al.~2008~\cite{Kalirai2008} for white dwarfs, Fryer et al.~2012~\cite{Fryer2012} for neutron stars and stellar black holes). The $1.5\,\Msun$ cutoff matches values used in Zumalac\'{a}rregui \& Shan~(2026)~\cite{ZumalacShah2026}. The remnant mass fraction, defined as the fraction of the total stellar mass formed in each generation that ends up locked into stellar remnants rather than returned to the ISM or retained in surviving low-mass stars, is taken directly from the Chabrier-IMF return fraction $R = 0.41$ and dark remnant mass fraction $D = 0.19$ of Madau \& Dickinson~(2014)~\cite{MadauDickinson2014} (their Eqs.~6 and 9). Under the instantaneous-recycling approximation, the mass surviving as low-mass stars, the mass returned to the ISM, and the mass locked in remnants sum to unity, which gives a remnant-to-surviving-star mass ratio of $D/(1-R-D) = 0.19/0.40 \approx 0.48$ for the stars+remnants population, so remnants carry $D/(1-R) = 0.19/0.59 \approx 32\%$ of its $\kappa_\star$.

\end{document}